\documentclass[letterpaper, 10 pt, conference]{ieeeconf}  

\IEEEoverridecommandlockouts                              

\usepackage{algorithmic}
\usepackage{graphicx}
\usepackage{textcomp}
\usepackage{xcolor}
\usepackage{graphics} 
\usepackage[outdir=./]{epstopdf}

\usepackage{pgfplots}
\pgfplotsset{compat=newest}
 \usetikzlibrary{plotmarks}
 \usetikzlibrary{arrows.meta}
 \usepgfplotslibrary{patchplots}
 \usepackage{grffile}
\usepackage{tikz}
\usetikzlibrary{shapes, fit, decorations.markings, matrix, positioning, fit, spy, patterns, shadows, calc, backgrounds, arrows.meta,spy}
\usepackage[american]{circuitikz} 
\definecolor{mustard}{RGB}{7,194,201} 
\tikzstyle{place}=[circle,draw=black!50,fill=mustard, thick,  inner sep=0pt,minimum size=8mm]
\tikzstyle{connection}=[circle,fill=black,inner sep=1.5pt]
\usepackage{mathrsfs}
\definecolor{node_colour}{HTML}{CFF0FC}

\definecolor{mycolor1}{rgb}{0.00000,0.44700,0.74100}%
\definecolor{mycolor2}{rgb}{0.85000,0.32500,0.09800}%
\definecolor{mycolor3}{rgb}{0.92900,0.69400,0.12500}%
\definecolor{mycolor4}{rgb}{0.49400,0.18400,0.55600}%
\definecolor{mycolor5}{rgb}{0.46600,0.67400,0.18800}%

\tikzstyle{place}=[circle,dashed, draw=black!50, thick,  inner sep=0pt,minimum size=15mm]
\tikzstyle{connection}=[circle,fill=black,inner sep=1.5pt]

\usepackage[font=footnotesize,caption=false]{subfig}
\usepgfplotslibrary{fillbetween}

\usepackage{mathtools} 
\usepackage{amsmath,amssymb,amsfonts}
\usepackage{amsthm}
\usepackage{mathdots}
\usepackage{commath}
\usepackage{bbm}
\usepackage{dsfont}
\DeclareMathOperator{\sech}{sech}
\def\BibTeX{{\rm B\kern-.05em{\sc i\kern-.025em b}\kern-.08em
    T\kern-.1667em\lower.7ex\hbox{E}\kern-.125emX}}
    
\newtheorem{theorem}{Theorem}

\newtheorem{assumption}{Assumption}

\theoremstyle{definition} 
\theoremstyle{remark}
\newtheorem{remark}{Remark}

\newcommand{\ts}[1]{{\textnormal{#1}}}

\newcommand{\ie}{\emph{i.e.}\ }

\newcommand{\eg}{\emph{e.g.}\ }

\newcommand{\mc}{\mathcal}

\newcommand{\mbb}{\mathbb}

\newcommand\st{\colon~}

\usepackage{cite}

\title{\LARGE \bf
Constrained Regulation of DC-DC Power Converters under Constant Power Load/Supply via Reciprocal Barrier Functions}
\author{Grigoris Michos, and Christos K. Verginis
\thanks{This research was funded by CETPartnership, the Clean Energy Transition Partnership under the 2024 joint call for research proposals, co-funded by the European Commission (GA N\textdegree 101069750) and Swedish Energy Agency (SWEA). Grigoris Michos and Christos K. Verginis are with the Department of Electrical Engineering, Division of Signals and Systems, Uppsala University, Sweden. {\tt\small (e-mail: grigorios.michos@angstrom.uu.se, christos.verginis@angstrom.uu.se}}.%
}

\begin{document}
\maketitle

\begin{abstract}
	This paper considers the regulation problem of DC-DC power converters subject to state constraints and under the destabilizing effect of fluctuating constant power load/supply. We propose a novel control methodology that employs a reciprocal barrier function transformation to enforce boundedness of the state trajectories within the desired operating region. Contrary to quasi-steady-state approaches, we do not assume time scale separation between the current and voltage subsystems; instead, we rigorously prove boundedness and stability with the states operating with similar time constants. This allows the formulation of sufficient boundary conditions on the tuning parameters that guarantee both overcurrent protection and bounded voltage deviations from the rated value. The efficiency of the proposed control approach is illustrated in two simulation scenarios, adopting both sinusoidal and step variations of the output demand/supply.
\end{abstract}

\section{Introduction}

A wide range of applications employ DC-DC power converters, ranging from electrical vehicles, DC Microgrids, HVDC transmission networks etc. \cite{Barnes2017,Xie2025,Sun2025}. Power converters are also essential for the integration of renewable energy resource units into the utility grid, acting as interfacing devices at connections points. In many cases, power converters need to interface electronic loads or power electronic systems that are tightly regulated, resulting in a constant power demand interaction \cite{Jing2026}. Furthermore, in applications where devices allow for bidirectional power flow, such as battery energy storage systems (BESS), power converters are required to handle both modes, \ie when the connected element acts as a Constant Power Load (CPL) or Constant Power Source (CPS), \eg during BESS charging and discharging periods \cite{Xu2016}.

Contrary to resistive or inductive loads, the presence of CPLs implies that variations in voltage must be met with inversely proportional variations in injected current, in order to maintain a constant supplied power. Hence, CPLs display negative incremental impedance characteristics, a behaviour that has been shown to destabilize power systems \cite{Michos2025,Xing2025}. In an effort to introduce guarantees in the presence of CPLs, many studies have focused on investigating this dynamic behaviour, \eg see \cite{Ferguson2023,Sadabadi2025,Cucuzzella2023,DePersis2018,Malan2024} and references therein. Nevertheless, as also noted by \cite{Xing2025}, a consistent assumption in the literature is the upper boundedness of the constant power flow by the passive components. This can be a particularly conservative, especially in applications consisting of a large penetration of electronic loads. Amid the ever-increasing presence of non-passive components in the utility grid, it is necessary to investigate the conditions under which a system remains stable with purely constant power interactions.

A second important topic is the enforcement of constrained converter operation, within a desired region. These constraints arise naturally, either from actuation limitations or the need to protect the equipment from high current/voltage transients that can damage the electronic components. This is particularly important in the presence of CPL/CPS behaviour, which displays high transients during fluctuations of the CPL/CPS demand/supply \cite{Zhang2019}. This problem has been traditionally handled by adopting saturation devices that limit the reference values of the outer/inner loops. However, this method does not guarantee constraint satisfaction during transient state, and it has been shown that saturation devices can lead to performance degradation and instability \cite{Vorobev2017,Bottrell2014}. Furthermore, non-smooth saturation functions are often incompatible with analytic methods. Nonlinear and optimal control methods have also been developed to enforce constraint operation, either via MPC methods \cite{Zhang2025,Michos2024a,Michos2022a}, set invariance control \cite{Braitor2022,Michos2026,Abdirash2025}, or adaptive control \cite{Wang2024,Jing2026}, among others. While optimal control methods are promising, in practice these are difficult to implement due the requirement to discretize a system operating in small time scales. Furthermore, many studies assume a quasi-steady-state behaviour, where the stability analysis studies the voltage and current subsystems separately by assuming steady state behaviour of the coupling terms.

In this paper, we develop a novel control methodology for DC-DC power converters, to enforce closed-loop system stability, constrained operation, and robustness to fluctuating CPL/CPS demand/supply. Inspired by Prescribed Performance Control (PPC) and Reciprocal Barrier-Function methodologies \cite{Bechlioulis2014,Verginis2024a}, we adopt a state transformation to an unconstrained domain and formulate sufficient conditions that guarantee the desired behaviour. Contrary, to conventional PPC approaches, and their respective applications in power converter control \cite{Xie2025,Wang2025,Jing2026}, instead of bounding the tracking error, we seek to restrict the state trajectories within pre-defined, time invariant sets. Furthermore, contrary to \cite{Vorobev2017,Braitor2022,Michos2026,Skaga2025}, we do not assume time scale separation between the current and voltage dynamics, and contrary to \cite{Ferguson2023,Sadabadi2025,Cucuzzella2023,DePersis2018,Malan2024}, we only consider the presence of purely CPL demand. Finally, we simultaneously enforce both current and voltage constraints in the presence on non linear load demand/supply, as opposed to previous works ( e.g., \cite{Braitor2022,Michos2026,Michos2025,Abdirash2025,Kosaraju2022}).

The rest of the paper is organized as follows. Section \ref{sec:problem_form} describes the system modelling, invoked assumptions, and formulates the control objectives. Section \ref{sec_Control_design} presents the main results including boundedness of the state trajectories and stability of system equilibria. Then, Sections \ref{sec_sims} and \ref{sec_conclusions} provide, respectively, simulation results under the proposed control law and a few concluding remarks and future research directions.

\section{Notation}\label{sec:notation}
%
The sets of real, positive real, and non-negative real numbers are denoted by $\mbb{R}$, $\mbb{R}_{>0}$, and $\mbb{R}_{\geq 0}$ respectively. For the $n$-dimensional set $\mc{A} \subset \mbb{R}^{n} $, we denote with $\ts{int}(\mc{A})$ and $\partial \mc{A}$ its interior and boundary sets respectively.

Let $\mc{X} \coloneqq \left\{ x \in \mbb{R} \st   |x| \leq x_{ub}\right\}$ denote a desired symmetric state constraint for a state $x \in \mbb{R}$, where $x_{ub} \in \mbb{R}$ denotes the upper bound. Then, considering an admissible target state $x_d \in \mc{X}$, define the tracking and normalized errors respectively as
\begin{subequations}
	\begin{align}
		e   & \coloneqq x-x_d            \\
		\xi & \coloneqq \frac{e}{x_{ub}}
	\end{align}
\end{subequations}
and state transformation $ \chi \st \ts{int}(\mc{X}) \to (-\infty,\infty)$ given by
\begin{equation}
	\chi(\xi) \coloneqq \mbb{T}(\xi) \coloneqq \frac{1}{2} \ln \left( \frac{1+\xi} {1-\xi} \right).
	\label{eq:chi_def}
\end{equation}
with inverse $\mbb{T}^{-1}(\cdot) = \tanh(\cdot)$.
\section{Problem formulation}\label{sec:problem_form}

\subsection{System Modelling}
\begin{figure}[t]
	\centering
	\resizebox{0.9\columnwidth}{!}{%
		\begin{circuitikz}[american]

\coordinate (VBottom) at (0,0);

\node[npn,bodydiode,rotate=90](S) at (1.7,3){};

\draw (VBottom) to[battery1,invert,l=$E$] ++ (0,3) -- (S.D);
\draw (S.E) --++(1,0) coordinate(a1);
\draw (a1) to [cute inductor,l=$L$,i>^=$I$] ++(2,0) --++ (1,0) coordinate(a2);
\draw (a2) -- ++ (1.5,0) to[cI,l=$\frac{P}{v}$] ++(0,-3) --++(-1.5,0) coordinate (a3);
\node [ground] at (a3){};
\draw (a3) --++ (-3,0) coordinate(a4);
\draw (a4) -- (0,0);
\draw (a3) to [C,invert,*-*,l=$C$] (a2);
\draw (a4) to [D] (a1);
\draw (6.5,3) to [short,i=$I_{o}$] (8,3);

\node at (6.5,3.2){$v$};
\node at (9.3,2.8){${\color{red}\ts{CPL/CPS}}$};
\node at (8.2,1.5) [rectangle,minimum size=18mm,red,dashed,draw] {};
\end{circuitikz}
	}
	\caption{Circuit diagram of a DC-DC power converter connected in parallel to a constant power load.}
	\label{fig:buck}
\end{figure}
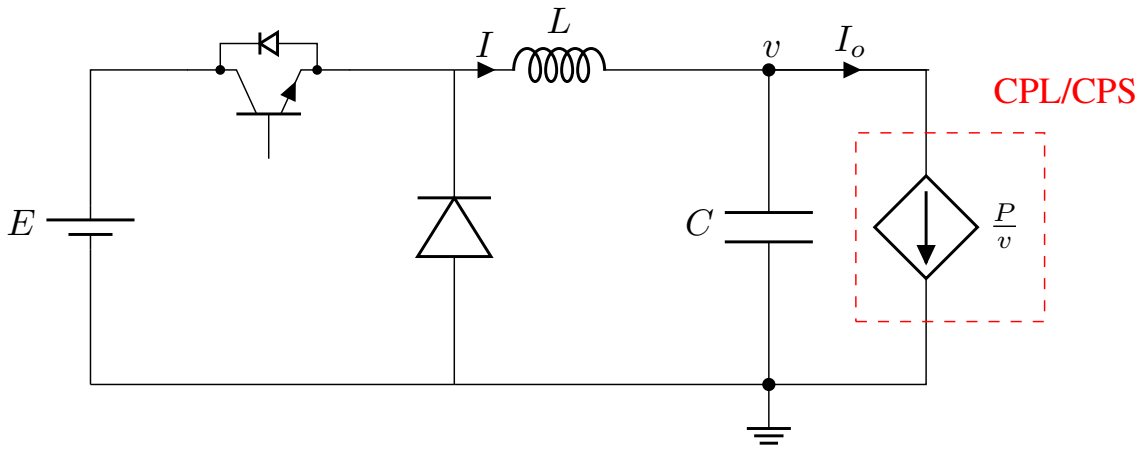

In this paper, we consider the regulation problem of a DC-DC buck converter connected in parallel to a CPL/CPS, see Fig~\ref{fig:buck}. Utilizing the Kirchhoff laws, the system average model is computed as
\begin{subequations}\label{eq:open_loop_system}
	\begin{align}
		L \dot{I} = & dE  - v, \\
		C \dot{v} = & I - I_o,
	\end{align}
\end{subequations}
where, in this study, the output current is given by
\begin{equation}
	I_o = \frac{P}{v}
	\label{eq_I_o}
\end{equation}
In the above $L,C \in \mbb{R}$ denote the converter inductance and outer capacitance respectively. Then, $E \in \mbb{R}$ denotes the input DC voltage, $(I,v) \in \mbb{R}^2$ are the system states of the inner converter current and output capacitor voltage, while $d \in [0 \ 1]$ is the duty ratio of the switching element. In this study, we consider $P \in \mbb{R}$ as an unknown disturbance, and specifically we allow $P$ to take both negative and positive values. Then, we invoke the following assumption on the magnitude of external power demand.
\begin{assumption}[Bounded disturbance magnitude]\label{ass_load_demand}
	There exists a known and constant $P_{\max} \in \mbb{R}_{>0}$ such that $P \in \mc{W} \coloneqq \{ P \in \mbb{R} \st |P| \leq P_{\max}\}$.
\end{assumption}
We also invoke the following assumption on the system constraint set structure. Without loss of generality, we assume symmetric bounds on the state values, which simplifies both the notation and analysis of the following sections.
\begin{assumption}[State constraints]\label{ass_state_constraints}
	The system states are subject to polytopic constraint sets, with $\mc{I} \coloneqq \{I \in \mbb{R} \st |I| \leq I_{ub}\}$ and $\mc{V} \coloneqq \{v \in \mbb{R} \st  v_d - v_{ub} \leq v \leq v_d + v_{ub} \}$, where $v_d \in \mbb{R}_{>0}$ is the converter rated voltage.
\end{assumption}
Finally, the next assumption ensures the existence of a solution to the initial value problem defined by (\ref{eq:open_loop_system}).
\begin{assumption}[Power flow feasibility]\label{ass_feasible_load_demand}
	For any constant $\bar{P} \in \mc{W}$, there exist steady state values $(\hat{I},\hat{v}) \in \ts{int}(\mc{I} \times \mc{V})$ such that $\bar{P} = \hat{I}\hat{v}$.
\end{assumption}
We note that the power flow assumption is satisfied when (\ref{eq:open_loop_system}) is locally Lipschitz in $\ts{int}(\mc{I} \times \mc{V})$.

\subsection{Control Objectives}\label{ssec_control_objectives}

We can now formally define the desired control objectives.

\begin{itemize}
	\item The set $\mc{I} \times \mc{V}$ is robustly positive invariant under the solution of the dynamics (\ref{eq:open_loop_system}), \ie for any $\left( I(0), V(0) \right) \in \mc{I} \times \mc{V}$ and any $P \in \mc{W}$, it holds that, for all $t>0$, $(I(t),V(t)) \in  \mc{I} \times \mc{V}$.
	\item For any $P \in \mc{W}$, the corresponding equilibrium point $(\hat{I},\hat{v}) \in \mc{I} \times \mc{V}$ is asymptotically stable for system (\ref{eq:open_loop_system}).
\end{itemize}

\section{Control Design}\label{sec_Control_design}

In order to achieve the aforementioned control objectives, we introduce a nonlinear control law inspired by PPC  and reciprocal barrier function approaches. However, rather than focusing on enforcing some prescribed-time transient characteristics, we utilize the underlying theory to enforce boundedness and convergence of the system states inside the desired state constraint sets. First, we define the tracking errors
\begin{subequations}\label{eq_errors}
  \begin{align}
    e_v \coloneqq & v - v_d \label{eq:e_v},\\
    e_I \coloneqq & I - I_d, \label{eq:e_I}.
  \end{align}
  \end{subequations}
We note that Assumption \ref{ass_feasible_load_demand} implies
\begin{equation}
	\max\{|I_o|\} \coloneqq \frac{P_{\max}}{v_d - v_{ub}} < I_{ub}.
\end{equation}
Then, we define a constant $\omega>0$, that satisfies the equality
\begin{equation}
	\omega = \frac{1}{2} \left(I_{ub} - \frac{P_{\max}}{v_d - v_{ub}}\right)
	\label{eq_omega}
\end{equation}
Considering the above, the normalized current-voltage state errors are defined as
\begin{subequations}
	\begin{align}
		\xi_I = & \frac{e_I}{\omega} \\
		\xi_v = & \frac{e_v}{v_{ub}}
	\end{align}
\end{subequations}
which also results in the respective state transformations
\begin{subequations}\label{eq_chi}
	\begin{align}
		\chi(\xi_I) = & \frac{1}{2}\ln\left( \frac{1+\xi_I}{1- \xi_I} \right), \label{eq:chi_I} \\
		\chi(\xi_v) = & \frac{1}{2}\ln\left( \frac{1+\xi_v }{1-\xi_v }\right). \label{eq:chi_v}
	\end{align}
\end{subequations}
In addition, we define the reference current $I_d$ in a backstepping manner, where
\begin{equation}\label{eq_Ibar}
	I_d = (I_{ub} - \omega)\tanh\left(-k_2\chi(\xi_v) \right),
\end{equation}
for a positive control gain $k_2 \in \mbb{R}_{>0}$. Note that the use of $\tanh(\cdot)$ allows the introduction of a continuous differentiable saturation function on the generated references $I_d$, such that $|I_d| < I_{ub}-\omega$ holds at all times. Then, the proposed control law is formulated as
\begin{equation}
	d = \frac{u+v}{E},
	\label{eq:duty_ratio}
\end{equation}
with
\begin{equation}
	u = - k_1 \chi(\xi_I),
	\label{eq:control_law}
\end{equation}
and $k_1 \in \mbb{R}_{>0}$ the current loop tuning gain. Substituting (\ref{eq:duty_ratio}) and (\ref{eq:control_law}) into (\ref{eq:open_loop_system}) yields the closed loop form
\begin{subequations}\label{eq:closed_loop_system}
	\begin{align}
		\dot{I} & = -\frac{k_1}{L} \chi(\xi_I), \\
		\dot{v} & = \frac{I}{C} - \frac{P}{Cv}.
	\end{align}
\end{subequations}
The rest of this paper is dedicated in formulating sufficient conditions on the tuning parameters $k_1$ and $k_2$, such that the proposed control law meets the control objectives of Sec.\ref{ssec_control_objectives}.

\begin{remark}
	In practice, the control law in (\ref{eq:duty_ratio}) needs to adhere to the operating range $d \in [0,1]$. This is guaranteed by the proposed control law during steady state, since $\hat{u} = 0$ and $v_{d} - v_{ub} \leq \hat{v} \leq v_d + v_{ub}$, such that $v_d + v_{ub} < E$ implies $|\hat{d}| <1$ and $v_d - v_{ub} >0$ implies $\hat{d}>0$. However, during transient performance, this may not hold. The subsequent results will demonstrate that there exist a gain-dependent upper bound on the transformed error $\chi(\xi_I(t))$, which can be tuned \textit{a-priori} to guarantee boundedness of $u(t)$ and by extension feasibility of $d(t)$ both during transient and steady state performance.
\end{remark}

\subsection{Constraint satisfaction}
The next result investigates the conditions under which the proposed cascaded current-voltage controller guarantees boundedness of the state trajectories within the desired constraint sets.
\begin{theorem}[Positive Invariance]\label{theorem_invariance}
	Consider the closed-loop dynamics (\ref{eq:closed_loop_system}) with (\ref{eq:control_law}), (\ref{eq_errors}), and (\ref{eq_Ibar}). If the initial states satisfy $|e_I(0)| \leq \omega$, $|e_v(0)| \leq v_{ub}$ respectively, then, for all $t>0$ and $P \in \mc{W}$, it holds that, $I(t) \in \mc{I}$ and $v(t) \in \mc{V}$.
\end{theorem}
\begin{proof}
	The proof will be performed in two steps; First we establish the error voltage evolves within $(-v_{ub},v_{ub})$ which leads to boundedness of the voltage error time derivative. Then, we continue in showing boundedness of the current error in $(-\omega,\omega)$ to conclude constraint satisfaction for $(I(t),v(t))$.

	Consider the open set $\mc{O} =(-1,1) \times (-1,1)$. Note that $\mc{O} \neq \emptyset$ due to $(\xi_I(0),\xi_v(0)) \in \mc{O}$. Then, the Lipschitz continuity property of (\ref{eq:closed_loop_system}) in $\ts{int}(\mc{I} \times \mc{V})$ implies that $\left(\dot{\xi}_I, \dot{\xi}_v\right) \st \mc{O} \to \mbb{R}^2$ is a locally Lipschitz continuous map in $\mc{O}$. Therefore, according to \cite[Thm. 54]{Sontag2013}, there exist a time interval $t= [0,t_{\max})$ and a unique maximal solution $(\xi_I,\xi_v)\st [0,t_{\max}) \to \mc{O}$ for some positive constant $t_{\max}>0$. In addition, it holds that $|e_I(0)| < \omega$ and $|e_v(t)|< v_{ub}$ for all $t\in[0,t_{\max})$. 

	Consider now the energy-like function of the output capacitor $W_v = \frac{1}{2}C\chi(\xi_v)^2$. Then, differentiating with respect to time yields
	\begin{equation}
		\begin{split}
			\dot{W}_v = \chi(e_v) C \dot{\chi}(e_v) = \frac{J_{T}(\xi_v)}{v_{ub}} \chi(e_v) \left(I -\frac{P}{v}\right).
		\end{split}
	\end{equation}
	where $J_{T}(\xi_v) = \frac{1}{1-\xi_v^2} >0$. Substituting for (\ref{eq:e_I}) and (\ref{eq_Ibar}),
	\begin{multline}
		\frac{v_{ub}}{J_{T}(\xi_v)}\dot{W}_v =-\left(I_{ub} - \omega\right) \tanh \left( k_2\chi(\xi_v) \right) \chi(\xi_v) \\
		+ \chi(\xi_v) \left(e_I -\frac{P}{v}\right),
	\end{multline}
	or
	\begin{multline}
		\frac{v_{ub}}{J_{T}(\xi_v)}\dot{W}_v \leq - \left(I_{ub}-\omega\right)\tanh \left(k_2 |\chi(\xi_v)| \right)|\chi(\xi_v)| \\
		+ |\chi(\xi_v)| \left| e_I - \frac{P}{v} \right|.
	\end{multline}
	Now define
	\begin{equation}
		d_v = \frac{\max_{(I,v) \in \Omega, P \in \mc{W}} \left|e_I - \frac{P}{v}\right|}{I_{ub} - \omega}.
	\end{equation}
	From the above, $\dot{W}_v \leq 0$ holds for all $|\chi(e_v)|$ that satisfy
	\begin{equation}
		|\chi(\xi_v)| \geq \frac{1}{k_2}\tanh^{-1} \left(d_v\right),
	\end{equation}
	Note that, Assumption \ref{ass_feasible_load_demand}, enforces feasibility of the power flow problem, such that $I_{\ts{o}} = \frac{P}{v} \in \ts{int}(\mc{I})$ is satisfied for any $P \in \mc{W}$ and $v \in \ts{int}(\mc{V})$. Furthermore, $|\xi_I(t)|<1,|\xi_v(t)| <1$ for all $t\in[0,t_{\max})$, and from (\ref{eq_omega}) yields
	\begin{equation}
		\begin{split}
			\max_{\substack{(I,v) \in \mc{I} \times \mc{V},  \\ P \in \mc{W}}} \left|e_I - \frac{P}{v}\right| &\leq |e_I| + \frac{P_{\max}}{v_d-v_{ub}} \\
			 & < \omega + I_{ub} - 2 \omega = I_{ub} -\omega
		\end{split}
	\end{equation}
	The above describe the worst-case scenario of having maximum current error and maximum load current demand. Hence, it holds that
	\begin{equation}
		d_v < \frac{I_{ub} - \omega}{I_{ub} - \omega}= 1
	\end{equation}
	and thus $\tanh^{-1}\left(d_v \right)$ is well-defined and bounded. Hence, $\dot{W}_v<0 $ for $|\chi(\xi_v)| > \frac{1}{k_2} \tanh^{-1}(d_v)$ and there exists a finite constant $\beta_v >0$, which renders the set $\left\{\chi(\xi_v) \st |\chi(\xi_v))| \leq \beta_v  \right\}$ positive invariant under the solution of the voltage subsystem. Hence it also holds that $|\xi_v| = |\tanh(\chi(\xi_v)| \leq \tanh(\beta_v) \leq 1$ and thus $|e_v|\leq \tanh(\beta_v)v_{ub} < v_{ub}$. In addition,
	\begin{equation}
		\begin{split}
			\left|\dot{\chi}(\xi_v)\right| & =                                                                                                                                \\
			                               & \left| \frac{J_{T}(\xi_v)}{v_{ub}} \left( e_I - (I_{ub}-\omega) \tanh \left(k_2 \chi(\xi_v) \right) - \frac{P}{v} \right)\right| \\
			                               & \leq \bar{\alpha}_{v} \left( I_{ub} - \omega + \max\left\{\left| e_I - \frac{P}{v}\right|\right\} \right)                        \\
			                               & < 2\bar{\alpha}_v \left( I_{ub} - \omega\right),
		\end{split}
	\end{equation}
	where
	\begin{equation}
		\bar{\alpha}_v = \max_{|e_v| \leq \tanh(\beta_v)v_{ub} }\left(\frac{J_{T}(\xi_v)}{v_{ub}}\right) = \frac{J_{T}(\tanh(\beta_v))}{v_{ub}}>0
	\end{equation}

	The next step is to investigate the behaviour of the current subsystem. Consider the energy-like function of the converter inductor $W_I = \frac{1}{2}L \chi(e_I)^2$, with time derivative
	\begin{multline}
		\dot{W}_I  = \chi(\xi_I) \frac{J_T(\xi_I)}{\omega} L \left(\dot{I} - \dot{I}_d\right)                                                \\
	\end{multline}
	or
	\begin{multline}
		\dot{W}_I = -k_1 \frac{J_T(\xi_I)}{\omega} \chi(e_I)^2 \\
		+ L k_2\chi(\xi_I)\frac{J_T(\xi_I)}{\omega} (I_{ub}-\omega) \sech^2\left(k_2 \chi(\xi_v) \right) \dot{\chi}(\xi_v)
	\end{multline}
	Then,
	\begin{multline}
		\frac{\omega}{J_T(\xi_I)} \dot{W}_I  \leq  -k_1\chi(\xi_I)^2 +  2L k_2\bar{\alpha}_v(I_{ub} - \omega_I)^2 |\chi(\xi_I)|,
	\end{multline}
	and thus $\dot{W}_I <0$ for $|\chi(\xi_I) | > \frac{k_2}{k_1} L (I_{ub} - \omega)^2 \bar{\alpha}_v $. Note that the above is well-defined for any $k_1, \ k_2 >0$. Then, similar to the previous case, there exists a constant $\beta_I >0$ such that $|\chi(\xi_I(t))| \leq \beta_I$ and $|\xi_I| = |\tanh(\chi(\xi_I))| \leq \tanh(\beta_I) < 1$. Consequently $|e_I| \leq \tanh(\beta_I) \omega < \omega$. Further observe that
	\begin{equation}
		|I| - |I_d| \leq |e_I| < \omega
	\end{equation}
	and
	\begin{equation}
		|I|  < \omega + |I_d| < \omega + I_{ub} - \omega = I_{ub}.
	\end{equation}
	Similarly $|e_v|=|v - v_d| < v_{ub}$. Therefore, the above allow us to conclude that, if $|v(0) - v_d| \leq \tanh(\beta_v)v_{ub}$ and |$I(0)| \leq \tanh(\beta_I) \omega + |I_d(v(0))|$, then, it holds that,
	\begin{equation}
		\begin{split}
			v(t) \in & \left\{ v \st |v - v_d| \leq  \tanh(\beta_v)v_{ub} \right\} \subset \mc{V}                \\
			I(t) \in & \left\{ I \st |I| \leq \tanh(\beta_I)\omega+I_d\left(v(t)\right) \right\}  \subset \mc{I}
		\end{split}
	\end{equation}
	for all $t\in [0,t_{\max})$. Furthermore, any initial states satisfying $\tanh(\beta_v)v_{ub} \leq v(0) < v_{ub}$ and $\tanh(\beta_I) \omega + |I_d(v(0))| \leq |I(0)| < I_{ub}$, respectively enter $\left\{ v \st |v - v_d| \leq  \tanh(\beta_v)v_{ub} \right\}$ and $\left\{ I \st |I| \leq \tanh(\beta_I)\omega+I_d\left(v(t)\right) \right\}$ in finite time. Finally, note that $(\xi_I,\xi_v) \in [-\tanh(\beta_I),\tanh(\beta_I)] \times [-\tanh(\beta_v),\tanh(\beta_v)]\subset \mc{O}$ holds for all $t = [0,t_{\max})$ and any $t_{\max}>0$. Therefore, applying \cite[Prop. C.3.6]{Sontag2013}, we can conclude that $t_{\max} = \infty$. This concludes the proof.
\end{proof}

The proof of Theorem \ref{theorem_invariance} reveals how the proposed bound on the current error $e_I$ allows boundedness of the voltage solution $v(t)$ in $\mc{V}$. Specifically, by guaranteeing that the current $I(t)$ remains close to the generated reference $I_d$, the system is able to meet the constant power requirement and enforce safe operation.

\subsection{State convergence}

Having established positive invariance of $\ts{int}(\mc{I} \times \mc{V})$ under the solution of the dynamics, the next step is to investigate whether the trajectories converge to a steady state value. The next result explores the conditions under which the proposed control law counteracts the destabilizing effect of the constant power element and guarantees convergence to an admissible steady state.

\begin{theorem}[Stability of the equilibria]
	Consider the closed loop dynamics in (\ref{eq:closed_loop_system}), a constant load demand/supply $\bar{P} \in \mc{W}$, and corresponding equilibrium point $\left(\hat{I},\hat{v}\right) \in \ts{int}(\mc{I}\times \mc{V})$. If the tuning parameters $k_1$ and $k_2$ satisfy the boundary conditions
	\begin{subequations}\label{eq:stab_con}
		\begin{align}
			k_1 > & \frac{L}{C} \frac{\omega P_{\max}}{(v_d- v_{ub})^2}, \label{eq_k_1_con_stab}                                                         \\
			k_2 > & \frac{P_{\max} v_{ub}(I_{ub} - \omega)(v_d - v_{ub})^2 }{(v_d - v_{ub})^4 (I_{ub} - \omega)^2 - P_{\max}^2}, \label{eq_k_2_con_stab}
		\end{align}
	\end{subequations}
	then, $\left(\hat{I},\hat{v}\right) \in \ts{int}(\mc{I}\times \mc{V})$ is a locally asymptotically stable equilibrium point.
\end{theorem}
\begin{proof}
	The system Jacobian matrix is computed as
	\begin{equation}
		\mc{J} =
		\begin{bmatrix}
			-\frac{k_1}{L} \frac{1}{\omega} & -\frac{J_{T}(\hat{\xi}_v)}{\omega v_{ub} L} k_1k_2 (I_{ub}-\omega)\sech^2\left(k_2 \chi(\hat{\xi}_v)\right) \\
			\frac{1}{C}                     & \frac{\bar{P}}{C\hat{v}^2}
		\end{bmatrix},
		\label{eq:Jacobian}
	\end{equation}
	where, similar to the proof of Theorem 1, $J_T(*) = \frac{1}{1-*^2}$. Then, the characteristic polynomial of $\mc{J}$ is given by
	\begin{equation}
		\lambda^2 -\ts{Tr}(\mc{J}) \lambda + \ts{det}(\mc{J}).
		\label{eq:char_J}
	\end{equation}
	To investigate the conditions such that $\mc{J}$ is a Hurwitz matrix, we utilize the Sylvester's Criterion. Then, the two conditions are: (a) $\ts{Tr}(J)<0$ and (b) $\ts{det}(J) >0$. For (a), we formulate a sufficient boundary condition on $k_1$ as
	\begin{equation}
		k_1 > \frac{L}{C}\frac{\omega \bar{P}}{\hat{v}^2}.
	\end{equation}
	Considering $|\bar{P}| \leq P_{\max}$, and $v_d - v_{ub} < \hat{v}$, the above yields the sufficient condition
	\begin{equation}
		k_1 > \frac{L}{C} \frac{\omega P_{\max}}{(v_d- v_{ub})^2}.
	\end{equation}
	Then, the matrix determinant condition (b) yields
	\begin{equation}\label{eq_jacobian_con_2}
		\frac{k_1 }{\omega LC} \left( \frac{J_T(\hat{\xi}_v)}{v_{ub}}k_2 (I_{ub}-\omega)\sech^2\left(k_2 \chi(\hat{\xi}_v) \right) - \frac{\bar{P}}{\hat{v}^2} \right) > 0.
	\end{equation}
	Observe that $\min\left( J_T(\hat{\xi}_I) \right)=1$. In addition, at equilibrium it holds that $\chi(\hat{\xi}_I) = \hat{e}_I = 0$, and thus, the transformation of the normalized voltage error equilibrium point $\hat{\xi}_v$ is computed from (\ref{eq_errors}) as
	\begin{equation}
		\chi(\hat{\xi}_v) = -\frac{1}{k_2} \tanh^{-1} \left(\frac{\hat{I}}{I_{ub}-\omega}  \right).
	\end{equation}
	Substituting in (\ref{eq_jacobian_con_2}) and using the identity $\sech^2\left(\tanh^{-1}(x)\right) = 1-x^2$ results in
	\begin{equation}
		k_2 > \frac{\bar{P} v_{ub}(I_{ub} - \omega)\hat{v}^2 }{\hat{v}^4 (I_{ub} - \omega)^2 - \bar{P}^2}.
	\end{equation}
	Observe again that $|P| \leq P_{\max}$ and $v_d - v_{ub} < \hat{v}$ yield the sufficient boundary condition for $k_2$ as
	\begin{equation}
		k_2 > \frac{P_{\max} v_{ub}(I_{ub} - \omega)(v_d - v_{ub})^2 }{(v_d - v_{ub})^4 (I_{ub} - \omega)^2 - P_{\max}^2}.
	\end{equation}
	Note that the RHS of the above is guaranteed to be positive. Then, by applying \cite[Thm 4.7]{Khalil2014}, we can conclude that the system admits asymptotically stable equilibria in $\Omega \subset \mc{I} \times \mc{V}$.
\end{proof}
\begin{remark}
	It is important to highlight that the proposed control scheme allows us to avoid the adoption of a quasi-steady-state assumption, and consider similar time scales in the analysis of the cascaded current-voltage loops. Specifically, the required control stiffness is enforced by bounding the current error $e_I$ such that the current trajectory ``follows closely'' the voltage deviations caused by the CPL/CPS. Therefore, we can formulate specific boundary conditions on the control gains that \textit{a-priori} guarantee constraint satisfaction and stability of the equilibria.
\end{remark}
\begin{remark}
	We note that the stability conditions in (\ref{eq:stab_con}) include the filter parameters $L,C$. This is a direct result form avoiding quasi-steady-state assumptions, where the relative time constants remain in the stability analysis. In essence, this result introduces the requirement for faster evolution of the inner current in the lower bound of the current control loop gain; Larger values of $L$, and thus ``slower" open loop current dynamics, require larger values of $k_1$ to stabilize the system, while lower values of $L$, and thus ``faster" open loop current dynamics, relax the required lower bound on $k_1$. Similar statement can be made for $C$, which dictates the evolution speed of the voltage subsystem. While the explicit value of $L,C$ may be unknown in practice, it is often possible to compute respective upper and lower bounds such that computation of (\ref{eq:stab_con}) becomes possible.
\end{remark}

\section{Simulation Results}\label{sec_sims}

In this section, the closed-loop system is tested against two different simulation scenarios, in order to illustrate the control-theoretic properties established in Section \ref{sec_Control_design}. The proposed controller is implemented in the system depicted in Fig.~\ref{fig:buck}, where the desired state constraints are designed as $|I| \leq I_{ub} = 10 \ts{ A}$ and $ |v-v_d| \leq v_{ub} = 20 \ts{ V}$ respectively, with rated voltage $v_d = 400 \ts{ V}$, input DC voltage $E = 500 \ts{ V}$, and constant power magnitude $|P| \leq P_{\max} = 4 \ts{ kW}$. We chose $k_1 =50$ and $k_2=2$ to satisfy the boundary conditions.

\begin{figure}
	\centering
	\subfloat[Voltage trajectory and bounds]{%
		\includegraphics[width=0.47\linewidth]{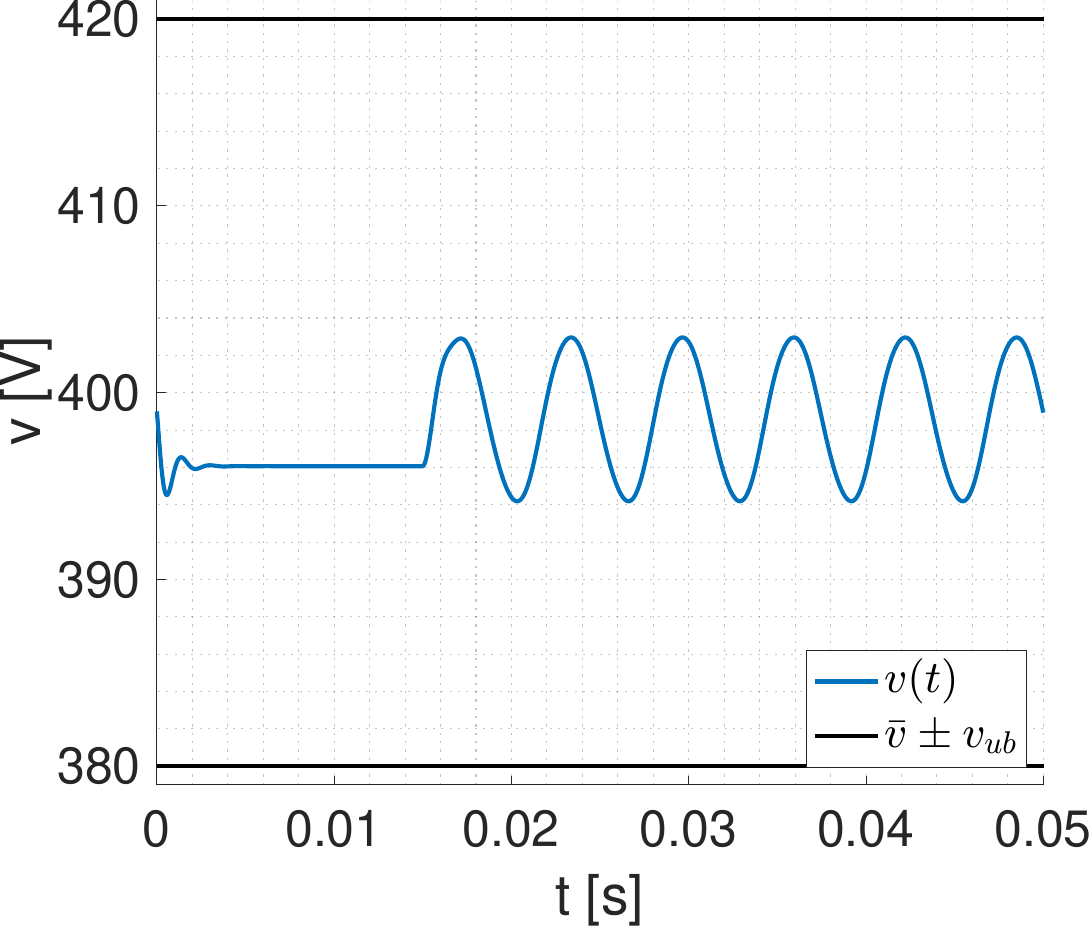}
	}
	~
	\subfloat[Current trajectory and bounds]{%
		\includegraphics[width=0.47\linewidth]{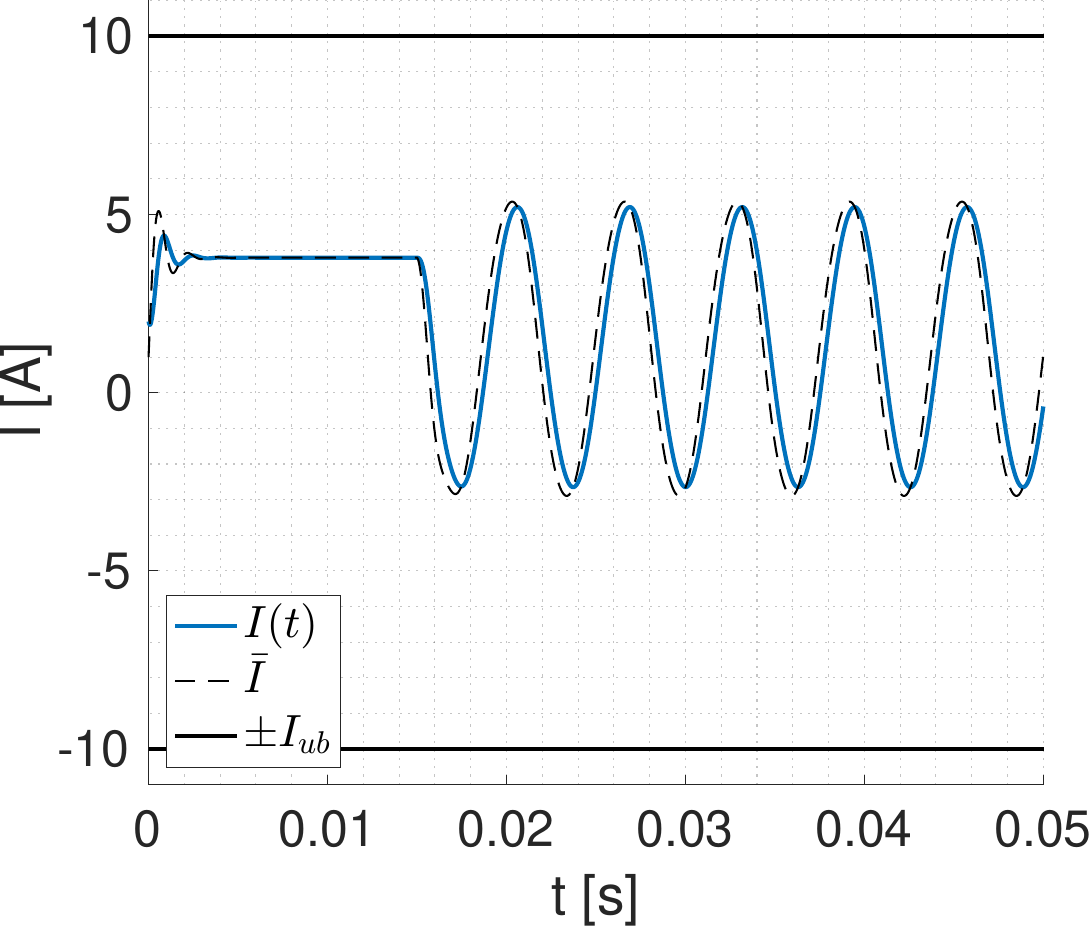}
	}
	\\
	\subfloat[Converter duty ratio]{%
		\includegraphics[width=0.47\linewidth]{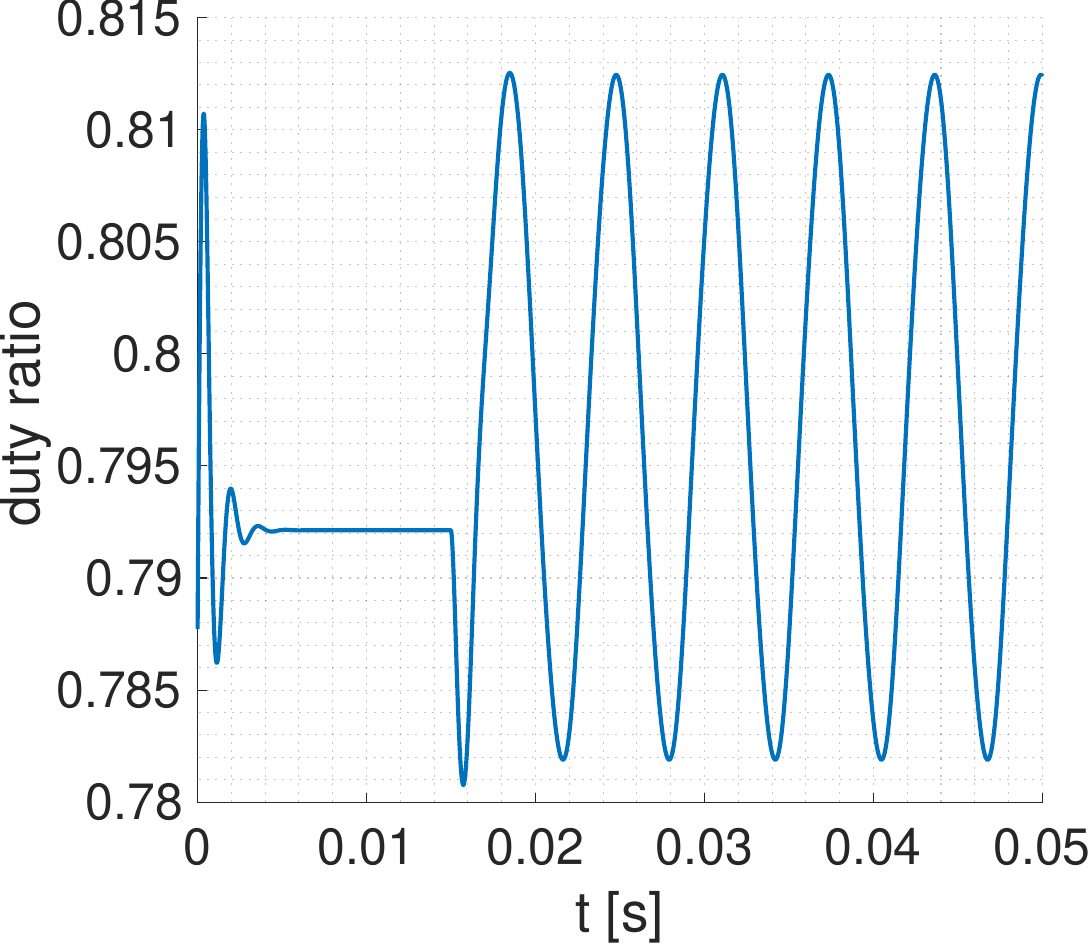}
	}
	~
	\subfloat[CPL demand and injected Power]{%
		\includegraphics[width=0.47\linewidth]{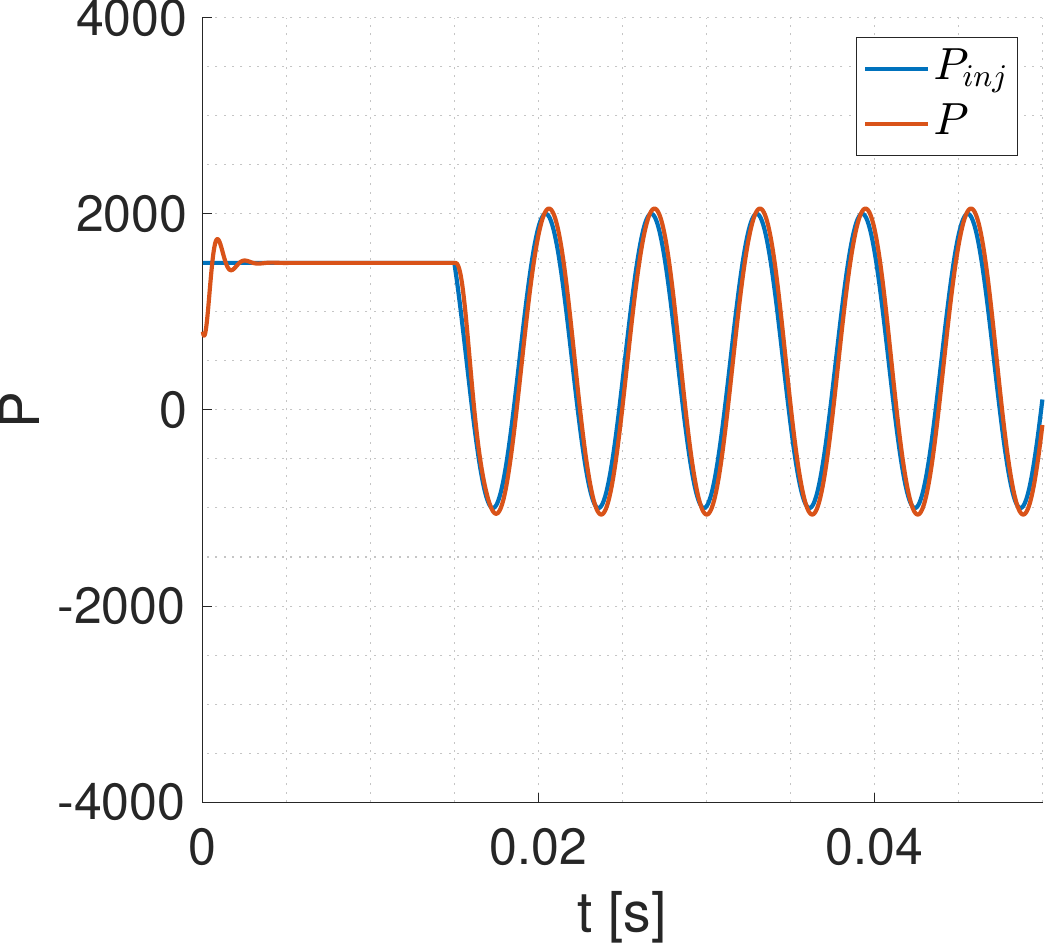}
	}
	\caption{Response of the closed loop system under sinusoidal CPL fluctuations.}
	\label{fig_sin}
\end{figure}

In the first simulation scenario, at time $t=0 \ts{ s}$, the converter feeds the constant power demand with $P = 500 \ts{ W}$. Then, at time $t = 0.015 \ts{ s}$, the output power takes the form $P = 500 + p_{\ts{peak}} sin(10^{3}t)$, where $\bar{p}=1.5\ts{ kW}$, hence quickly alternating between CPL and CPS mode. The system response including current and voltage state trajectories, duty ratio and power injection are depicted in Fig. \ref{fig_sin}. The converter is able to track the time varying reference $I_d(t)$ generated by the voltage trajectory, while simultaneously satisfy both voltage and current constraint requirements.

\begin{figure}
	\centering
	\subfloat[Voltage trajectory and bounds]{%
		\includegraphics[width=0.47\linewidth]{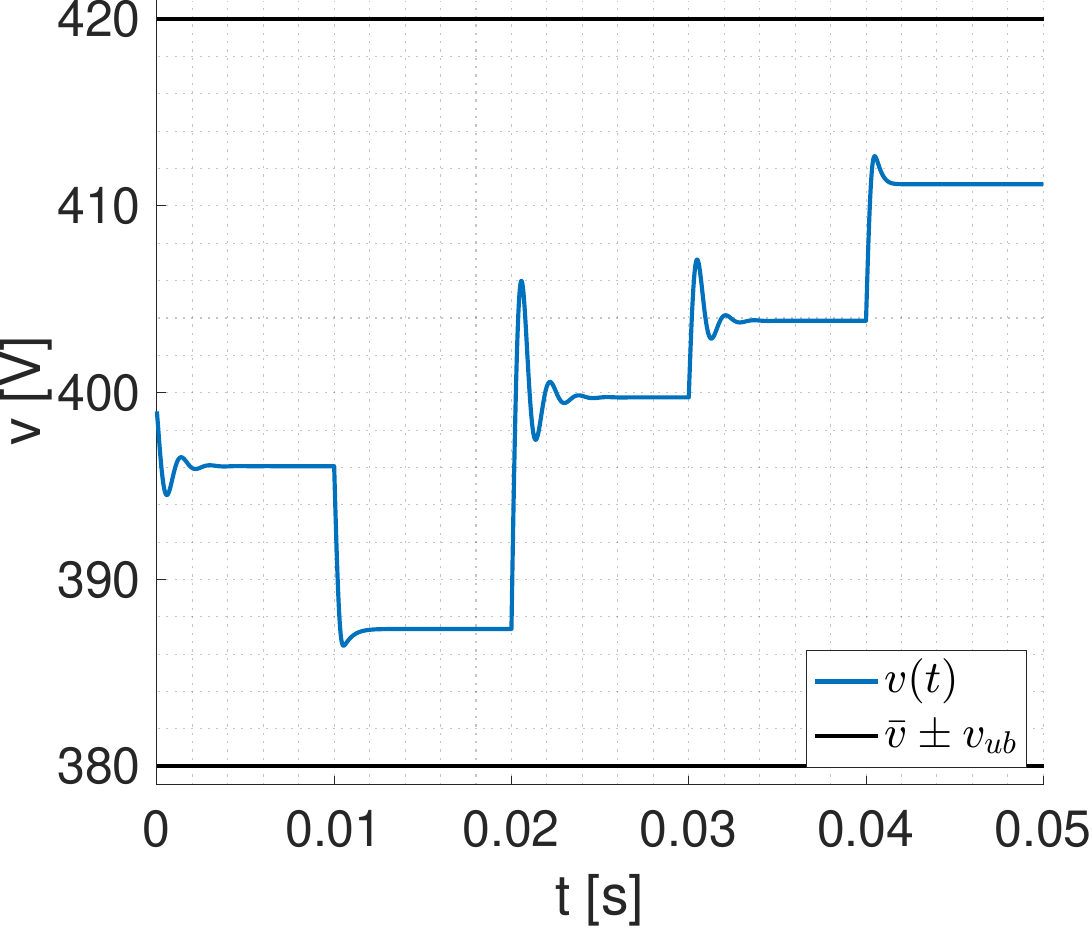}
	}
	~
	\subfloat[Current trajectory and bounds]{%
		\includegraphics[width=0.47\linewidth]{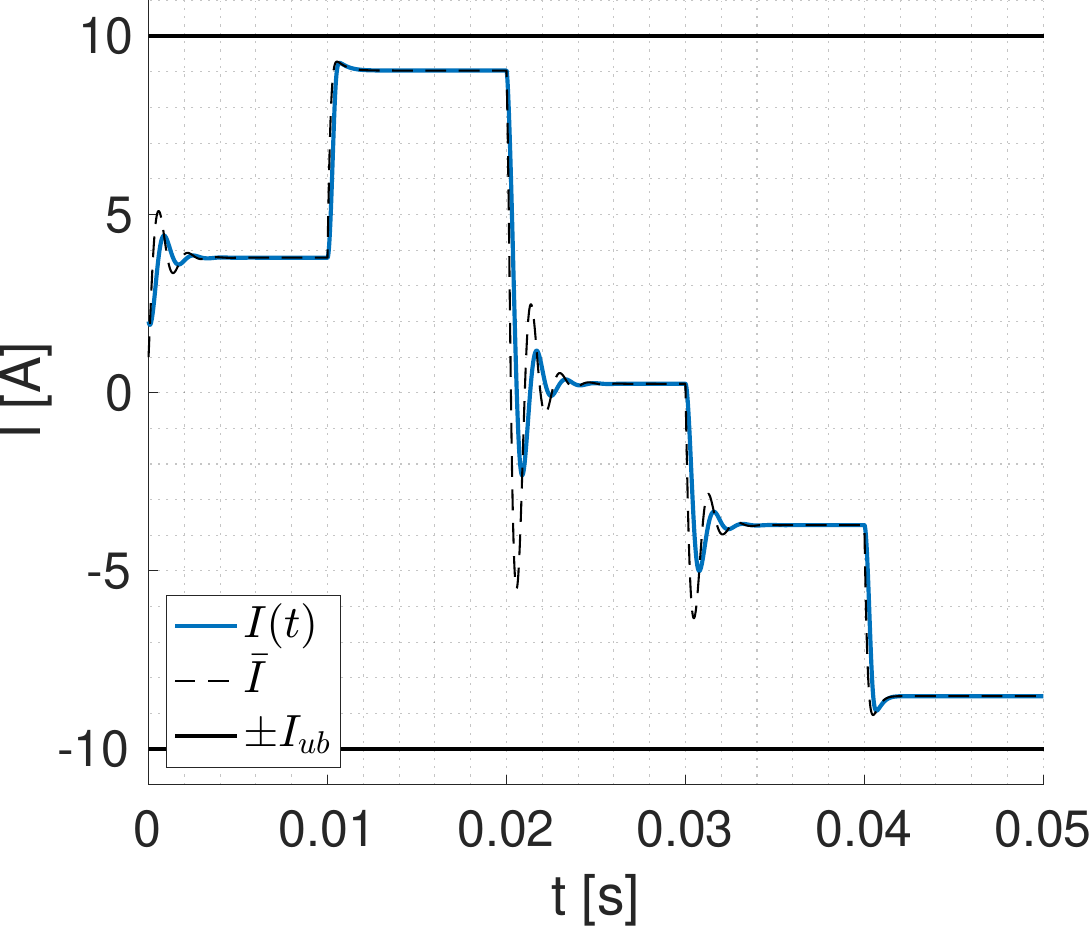}
	}
	\\
	\subfloat[Converter duty ratio]{%
		\includegraphics[width=0.47\linewidth]{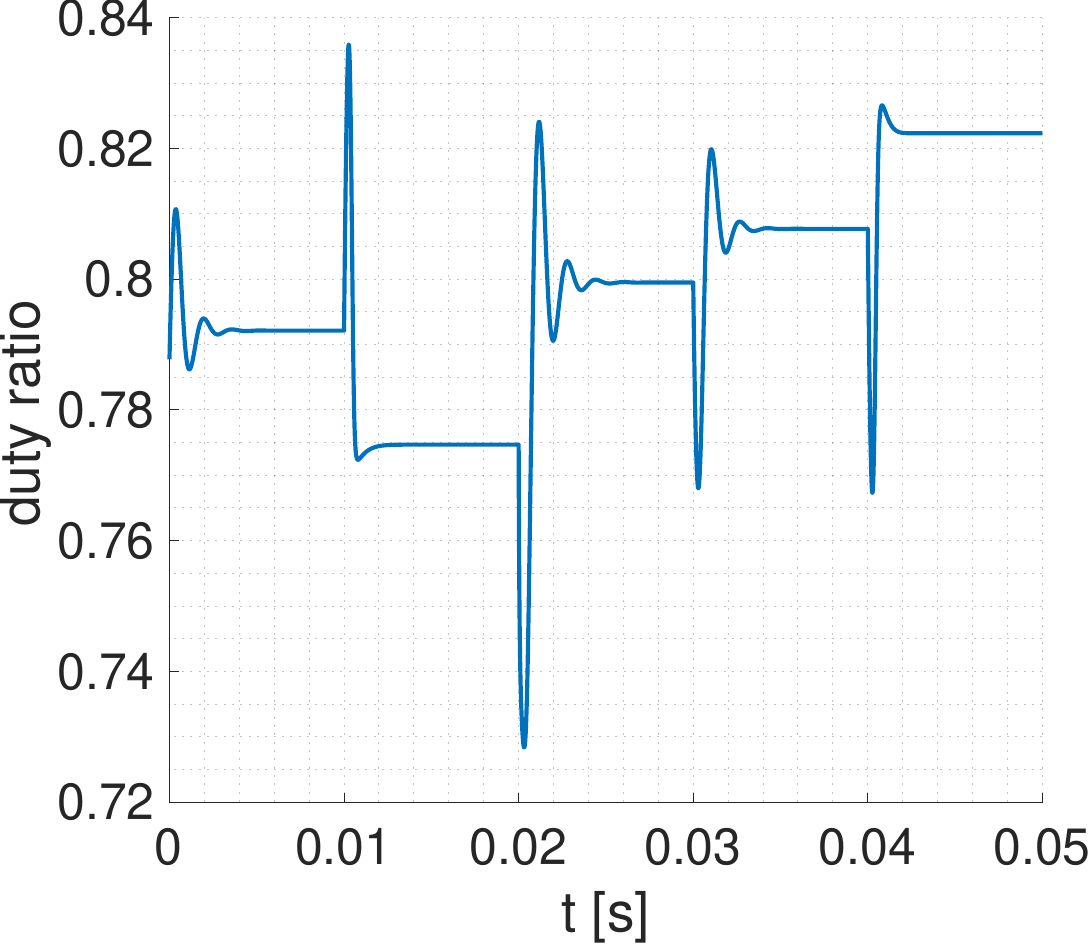}
	}
	~
	\subfloat[CPL demand and injected power]{%
		\includegraphics[width=0.47\linewidth]{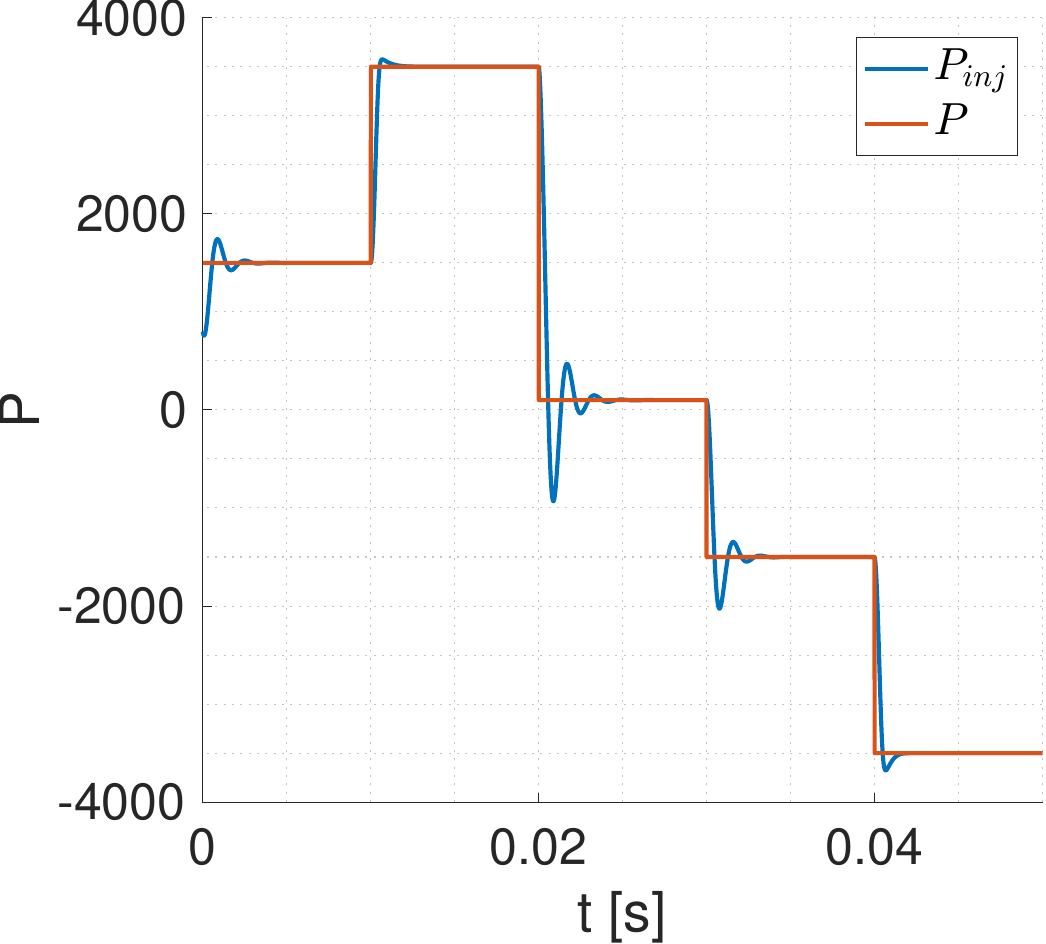}
	}
	\caption{Response of the closed loop system under CPL step changes.}
	\label{fig_step}
\end{figure}

The next simulation study adopts more abrupt load changes in the form of step changes. A series of load changes occur at times $t = 0.01 \ts{ s}$, $t = 0.02 \ts{ s}$, $t = 0.03 \ts{ s}$, and $t = 0.04 \ts{ s}$. This is illustrated in Fig~\ref{fig_step}, along with the respective state trajectories and converter duty ratio.

In both testing scenarios, the system trajectories are maintained within the desired operating range, despite large fluctuations of the load demand, demonstrating robustness to the CPL/CPS destabilizing effect. %

\section{Conclusions}\label{sec_conclusions}

This study presented a cascaded control architecture for DC-DC power converters connected to a CPL/CPS component. Inspired by PPC and reciprocal barrier function approaches, the proposed control law utilizes a logarithmic transformation to enforce desired state constraints and drive the system to an equilibrium point within the operating region. A control-theoretic approach was adopted to formulate sufficient boundary conditions on the tuning parameters such that the desired behaviour is achieved. This is contrary to traditional quasi-steady-state approaches that assume time scale separation between the current and voltage dynamics. Simulation results illustrated the effectiveness of the proposed control scheme under step and sinusoidal changes of the output power demand/supply. Future research directions include the integration of the proposed control scheme in a network system and eliminate steady state errors.

\bibliographystyle{IEEEtran}
\bibliography{library}
\end{document}